\documentclass[letterpaper,twocolumn,10pt]{article}
\usepackage{usenix2019_v3}

\usepackage{tikz}
\usepackage{amsmath}

\newcommand{\stitle}[1]{\vspace*{0.4em}\noindent{\bf #1\/}}
\newcommand{\squishlist}{
	\begin{list}{$\bullet$}
		{ \setlength{\itemsep}{1pt}
			\setlength{\parsep}{1pt}
			\setlength{\topsep}{2.5pt}
			\setlength{\partopsep}{0.5pt}
			\setlength{\leftmargin}{1em}
			\setlength{\labelwidth}{1em}
			\setlength{\labelsep}{0.6em}
		}
	}
	\newcommand{\squishend}{
	\end{list}
}

\usepackage{graphicx}
\usepackage{circledsteps}
\usepackage{subcaption}
\usepackage{svg}
\usepackage[table,xcdraw]{xcolor}
\usepackage{algorithm}
\usepackage{algpseudocode}
\usepackage{multirow}
\usepackage{pifont}
\usepackage{amssymb}

\begin{document}

\date{}

\title{FuxiElastic: Elastic Resource Management for Large-Scale Multi-Tenant \\ Serverless Computing in Alibaba Cloud}

\author{
{\rm Yuhao Lin}, {\rm Xianyang Zhao}, {\rm Jiawei Shen}, {\rm Zhi Li},
{\rm Mingyan Shao}, {\rm Xiduo Tian}, {\rm Junqing Xiao}, {\rm Pengyang Hou},\\
{\rm Chao Li}, {\rm Zhiguo Zhang}, {\rm Junhua Wang}, {\rm Xiaokai Zhou},
{\rm James Cheng}, {\rm Chuang Hu}, {\rm Jiawei Jiang}, {\rm Xiao Yan}
}

\maketitle

\begin{abstract}

Serverless computing has become a major cloud service due to its good usability and high flexibility. However, our long-term operational experience with Alibaba Cloud MaxCompute shows that managing resources for serverless clusters is challenging due to dynamic user workloads, high scaling overheads, and unexpected failures that violate SLAs. To tackle these challenges, we design and implement FuxiElastic, a resource scheduling service for production serverless platforms that integrates adaptive quota management, efficient resource scaling, and proactive SLA guarantees. Specifically, for multi-tenant quota management, FuxiElastic employs a red-black tree based max–min fairness algorithm to allocate resources quickly and fairly, providing adaptive maximum quota recommendations and automatic quota adjustment for users. To enable efficient scaling, FuxiElastic introduces an adaptive scaling mechanism on Elastic Compute Service (ECS), combining image-based fast scaling, minimum lifetime control, and request smoothing to improve responsiveness, enhance resource utilization, and support elastic distributed data processing. FuxiElastic defines quota satisfaction based SLAs and enables SLA-aware overselling to improve cluster utilization, while providing dynamic real-time resource compensation during cluster failures to maintain SLA compliance. Extensive experimental results show that FuxiElastic improves cluster resource utilization and user request fulfillment, reduces costs, provides fast elastic scaling, and meets the expected completion time upon failures.

\end{abstract}

\section{Introduction}

Serverless computing shifts resource management and system operations from users to cloud providers, enabling developers to build applications in an event-driven and on-demand manner \cite{du2022serverless, stojkovic2023mxfaas, wen2023rise}, thereby supporting workloads such as microservices \cite{szekely2024unifying}, large-scale data processing \cite{chen2024yuanrong}, and online inference \cite{fu2024serverlessllm}. By decoupling application logic from infrastructure provisioning, serverless computing outperforms traditional cloud models in terms of elasticity, deployment efficiency, and cost control \cite{liu2023demystifying, yang2022infless}. These advantages make serverless computing particularly suitable for workloads with highly dynamic resource demands. Consequently, serverless computing has been widely adopted by major cloud providers, including AWS Lambda \cite{aws-lambda}, Google Cloud Functions \cite{gcp-functions}, and Azure Functions \cite{azure-functions}.

In Alibaba Cloud, we operate an enterprise-grade serverless computing platform, named MaxCompute \cite{weng2026learned}, for large-scale data analytics workloads.
It processes tens of millions of jobs every day, with its scheduler managing more than 150,000 compute nodes and provisioning over 17 million CPU cores to support EB-scale data storage and analytics workloads. 
To ensure stable and fair resource sharing among tens of thousands of tenants, the platform employs a hierarchical quota mechanism with both upper and lower bounds on resource consumption, while elastically scaling underlying Elastic Compute Service (ECS) \cite{aliyun-ecs} resources based on demand. For critical applications, it also provides SLA guarantees on resource availability and job success rates to ensure predictable service quality.

However, with the rapid growth of serverless tenants, increasingly dynamic resource demands, and rising experience expectations, our production practice of elastic resource management in MaxCompute has revealed three key challenges:

\begin{figure*}[!t]
  \centering
  \begin{minipage}[!t]{0.30\textwidth}
    \centering
    \includegraphics[width=1\columnwidth]{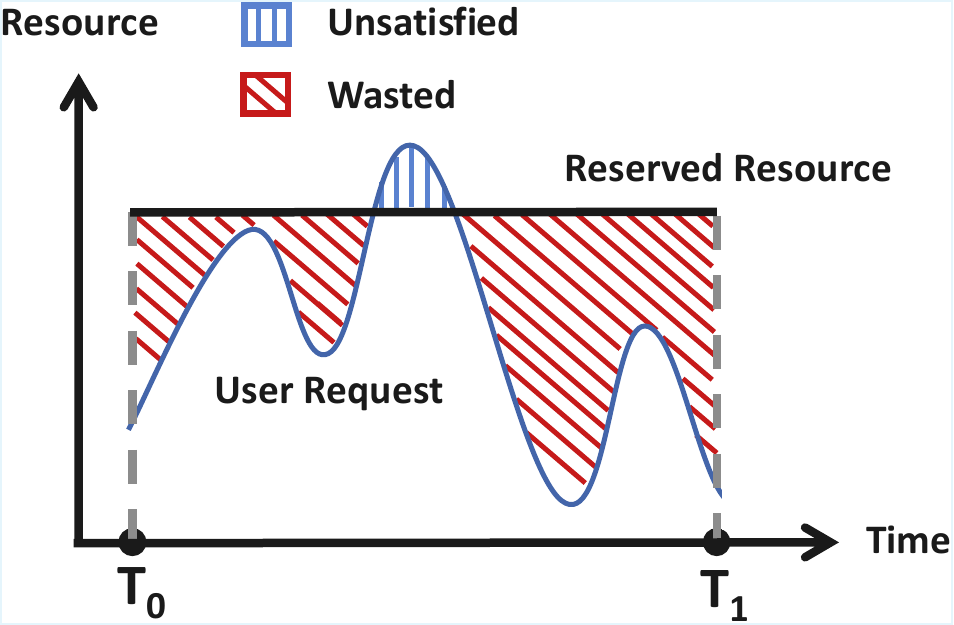}

    \caption{Illustration of static quota versus dynamic user request. Reserving fixed resources results in wasted resource and unsatisfied demand.}

    \label{fig:challenge_1}
  \end{minipage}
  \hfill
  \begin{minipage}[!t]{0.30\textwidth}
    \centering
    \includegraphics[width=1\columnwidth]{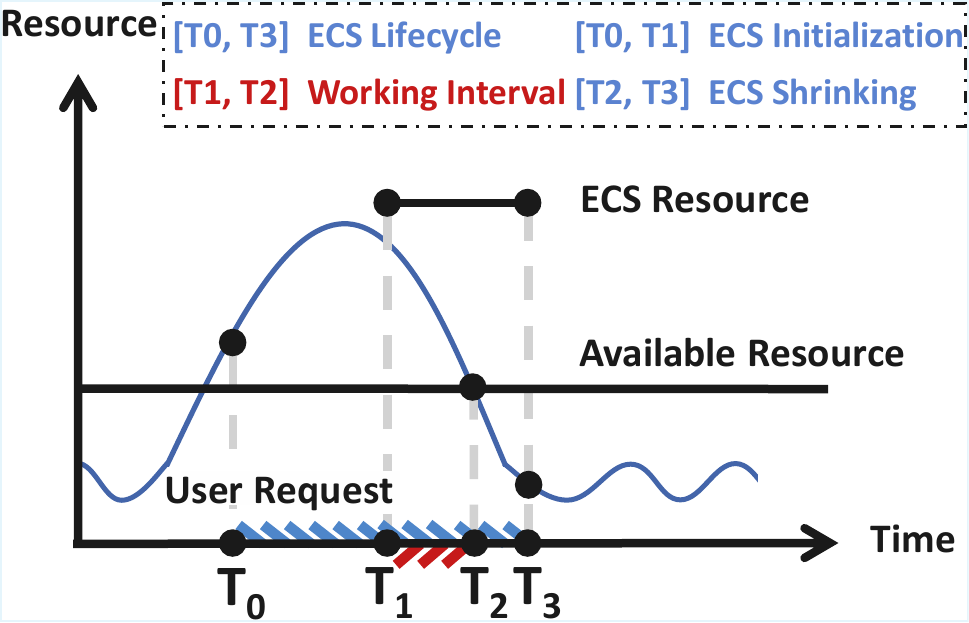}

    \caption{The timeline of resource scaling. 
    The utilization of ECS instances is low for short-lived workloads.}

    \label{fig:challenge_2}
  \end{minipage}
  \hfill
  \begin{minipage}[!t]{0.30\textwidth}
    \centering
    \includegraphics[width=1\linewidth]{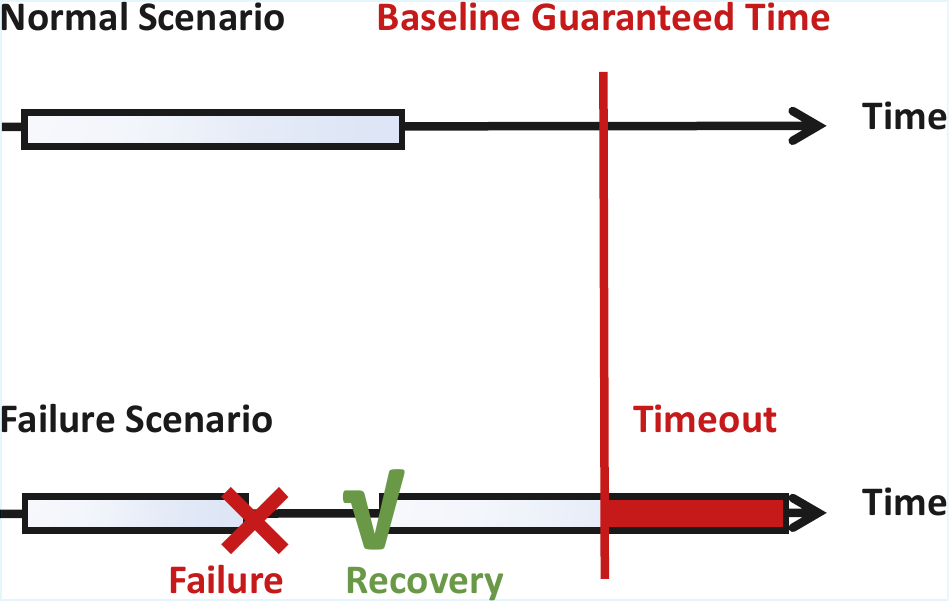}

     \caption{Normal job execution and failure recovery. Recovering failed job without resource compensation fails to meet expected completion time.}

    \label{fig:challenge_3}
  \end{minipage}
\end{figure*}

\squishlist

\item \textit{Static Quota Provisioning.} 
In a serverless cluster, the resources available to each user are constrained by quotas. Cloud providers such as AWS \cite{aws-service-quotas} typically assign static quotas to limit users' resource consumption, while allowing users to request quota increases when their demands exceed the assigned limits. As shown in Figure \ref{fig:challenge_1}, the region above the quota line represents unmet resource demands caused by quota constraints, whereas the region below the line indicates resource idleness due to demands falling below the quota limits. Therefore, static quotas waste resources during low-demand periods while restricting resource access during high-demand periods, simultaneously degrading both cluster utilization and service quality. This issue is further exacerbated in multi-tenant environments, where dynamic demands lead to continuously changing resource requirements. The system must rapidly adapt to these fluctuations while maintaining fairness, preventing high-demand users from monopolizing shared resources.

\item \textit{High Scaling Overhead.}
When user demands exceed the available resources, cloud providers typically expand the cluster capacity. However, this scaling process inevitably introduces startup and initialization delays. As shown in Fig.~\ref{fig:challenge_2}, taking ECS resource expansion as an example, a short-term workload burst at time $T_0$ triggers ECS scaling, but the ECS instances do not actually become available until time $T_1$. Later, when user demand decreases at time $T_2$, the scale-in operation is completed at time $T_3$. As a result, the effective working interval of the ECS resources is limited to $[T_1, T_2]$, which accounts for only a small portion of the entire ECS lifecycle, i.e., $[T_0, T_3]$. 
In our cluster, some ECS instances spend more than 80\% of their lifetime on these non-productive operations. This indicates that resource scaling should not only be fast but also consider the lifecycle of instances.

\item \textit{Passive Resource Guarantee.}
Existing serverless systems typically provide SLA for availability and job success rate. However, they lack a unified quantitative standard for measuring whether resource demands are satisfied, and therefore cannot provide users with explicit SLA guarantees on resource usage. 
In particular, when node failures, scheduler exceptions, or ECS instance startup failures affect normal job execution, existing cloud provider systems usually adopt post-hoc financial compensation (e.g., fee discounts) rather than compensating for the affected resources or delayed execution during the failure period. 
As illustrated in Figure \ref{fig:challenge_3}, after failure recovery and job re-execution, the overall execution time is prolonged and exceeds the expected job completion time. 
This demonstrates that financial compensation alone cannot guarantee the timely completion of user jobs before their deadlines, ultimately degrading users' actual experience.

\squishend

To address these challenges, we design FuxiElastic, a coordinated resource management framework for production serverless computing platforms. FuxiElastic integrates quota management, resource elasticity, and SLA guarantees into a unified closed-loop control framework, and has been deployed in production to efficiently manage and allocate resources in the Alibaba MaxCompute.

\squishlist

\item \textit{Adaptive Quota Management.}
FuxiElastic adopts a red-black tree based max–min fairness algorithm to adjust user quotas in real time, enabling fair resource allocation while satisfying the resource guarantees of all users with sub-millisecond-level responsiveness at the scale of tens of thousands of tenants. For on-demand users, FuxiElastic adaptively recommends implicit quota upper bounds based on historical information to prevent resource overuse. For reserved-resource users, FuxiElastic introduces \texttt{AutoScale} mechanism to provide elastic quota upper bounds for handling periodic and bursty demand spikes. Compared with static quotas, these designs improve both cluster utilization and request fulfillment.

\item \textit{Efficient Resource Scaling.}
FuxiElastic adopts an adaptive scaling mechanism that integrates pre-scaling with real-time scaling, enabling dynamic adaptation to both periodic and bursty workloads. 
To accelerate ECS instance provisioning, FuxiElastic adopts fast scaling based on pre-built snapshot images and employs staged fine-grained scaling to enable rapid readiness.
Furthermore, FuxiElastic enhances resource utilization through intelligent ECS lifetime management and burst smoothing of user requests.
Its elasticity capability also helps mitigate critical bottlenecks in distributed data processing, i.e., data Shuffle process.

\item \textit{Proactive SLA Guarantee.}
FuxiElastic defines an SLA metric based on the quota satisfaction rate to measure whether allocated resources satisfy user requests over a given time period. It further introduces an SLA-aware overselling strategy that safely reclaims unused resources as reclaimable cluster capacity based on historical workload patterns and conservative thresholds, enabling resource overselling without violating SLA guarantees. In addition, FuxiElastic provides proactive resource compensation for resource and time loss during failures, helping users quickly process pending jobs, thereby ensuring sustained SLA compliance and meeting expected job completion time.

\squishend

Experiments on our large-scale clusters demonstrate that FuxiElastic significantly improves the efficiency of serverless resource management. 
Specifically, the \textit{adaptive quota management} design 
achieves 8--15$\times$ faster large-scale quota provisioning compared to existing methods, 
improving request fulfillment by 24.7--55.1 percentage points over static quota schemes under dynamic workloads without sacrificing resource utilization. 
The \textit{efficient resource scaling} design accelerates scaling time by up to $48\times$, while improving resource utilization, request fulfillment rate, and ECS utilization, and eliminating shuffle bottlenecks. 
Meanwhile, the \textit{proactive SLA guarantee} design increases scheduling utilization and request fulfillment 
by 28.1 and 15.8 percentage points, while delivering 99.99\% SLA assurance for reserved resources.

Long-term production operation in Alibaba Cloud MaxCompute further yielded four lessons:
(1) adaptive quota caps for on-demand users are essential for resource isolation;
(2) elasticity efficiency depends on both scaling speed and service duration;
(3) compute elasticity must be matched by storage and network I/O elasticity for I/O-intensive workloads; and
(4) overselling should be governed by node-level utilization rather than quota headroom.

\begin{figure}[t]
  \centering
  \includegraphics[width=1\columnwidth]{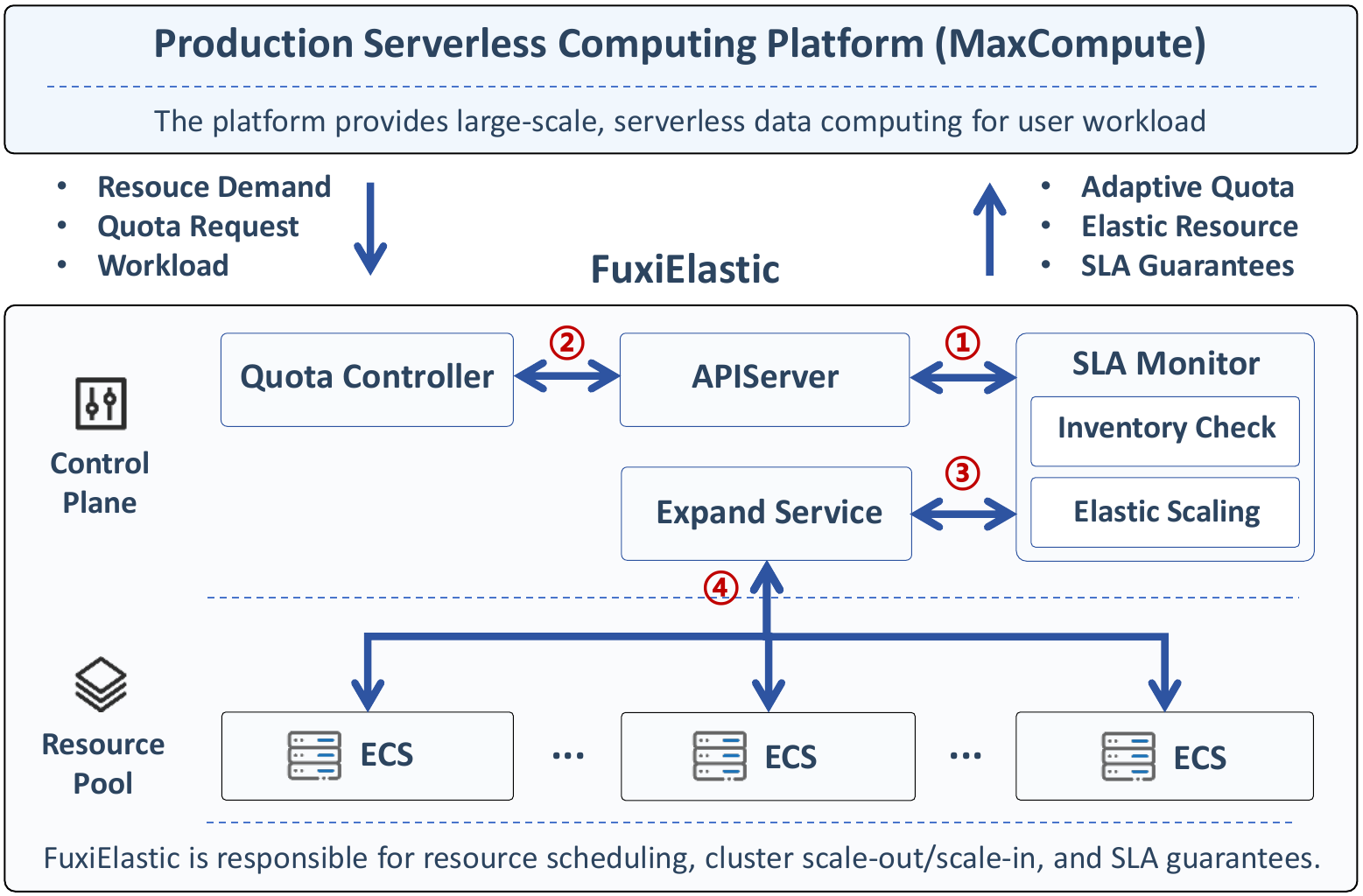}
  \caption{FuxiElastic Components and Interaction Workflow.}
  \label{fig:system}
\end{figure}

The main contributions of this paper are as follows:

\squishlist

\item Through our experience with MaxCompute, a large-scale serverless platform processing tens of millions of daily jobs across 150,000+ compute nodes, we identify three key resource management challenges in elastic serverless systems: static quota provisioning, high scaling overhead, and passive resource guarantee.

\item We present FuxiElastic, an adaptive resource scheduling service tailored for serverless computing, detailing its overall architecture and key design considerations.

\item We propose three core designs, i.e., \textit{adaptive quota management}, \textit{efficient resource scaling}, and \textit{proactive SLA guarantee}, to tackle the challenges of scheduling serverless clusters. These designs accelerate resource allocation and elastic scaling, improve resource utilization and request fulfillment, reduce costs, and provide strong SLA guarantees.

\item We share our experience in managing resources for a large-scale serverless platform, which may benefit practitioners.

\squishend

\section{System Overview}

In this section, we introduce the background and architecture of FuxiElastic, covering user types, quota rules, system components, scheduling workflow, and the lifecycle of ECS.

\subsection{User Types and Quota Rules}
\label{sec:user quota}

FuxiElastic associates resource usage modes with quotas. Reserved-resource users can choose \texttt{Prepaid} (long-term reserved resources), \texttt{Adhoc} (temporary reserved resources), or \texttt{AutoScale} (elastic resources beyond reservations; Section~\ref{sec:autoscale}). In contrast, on-demand users adopt the \texttt{Postpaid} model and are charged based on actual resource consumption. These modes differ in pricing and target different workload patterns.
Quota is the fundamental mechanism for resource isolation and sharing in FuxiElastic. Each user is assigned a guaranteed minimum quota (\texttt{MinQuota}) and a maximum quota (\texttt{MaxQuota}), while the actual allocated resources are recorded as \texttt{Runtime Resource}. Under resource contention, FuxiElastic allocates resources proportionally based on user priorities and weights (Section~\ref{sec:quota}). Quota semantics vary across usage modes. In \texttt{Prepaid}, \texttt{MinQuota} and \texttt{MaxQuota} are typically equal to reserve purchased capacity. \texttt{Postpaid} sets \texttt{MinQuota}=0 and uses \texttt{MaxQuota} to bound resource consumption. \texttt{Adhoc} temporarily increases both \texttt{MinQuota} and \texttt{MaxQuota}, while \texttt{AutoScale} extends the elastic range beyond reserved resources to absorb demand spikes.

\subsection{System Components and Workflow}
\label{sec: workflow}

As shown in Figure~\ref{fig:system}, FuxiElastic provides transparent resource management for our production serverless platform. The platform submits jobs, resource demands, and quota requests to FuxiElastic, which is responsible for quota management, elastic provisioning, and SLA guarantees.

The workflow of FuxiElastic consists of four stages: \ding{172} \textit{Inventory Check}, where SLA Monitor evaluates resource availability and SLA feasibility for incoming requests; \ding{173} \textit{Runtime Resource Allocation}, where Quota Controller computes user runtime resources based on quotas and cluster state; \ding{174} \textit{Elastic Resource Management}, where SLA Monitor triggers scaling when SLA violations are anticipated; and \ding{175} \textit{Scale-out and Scale-in}, where Expand Service provisions or reclaims resources to match workload demand.

\begin{figure}[t]
  \centering
  \includegraphics[width=1\columnwidth]{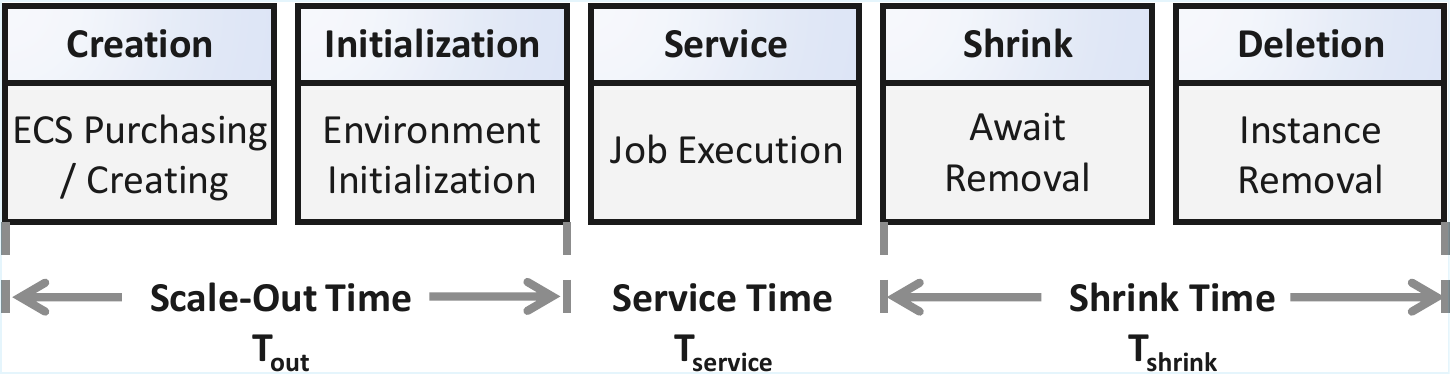}
  \caption{Illustration of the ECS Lifecycle.}
  \label{fig:life}
\end{figure}

\subsection{ECS Lifecycle}

The \textsf{Expand Service} manages the lifecycle of ECS instances. As shown in Figure~\ref{fig:life}, an instance progresses through five phases: \textit{Creation}, \textit{Initialization}, \textit{Service}, \textit{Shrink}, and \textit{Deletion}, corresponding to provisioning, cluster integration, workload execution, scale-in draining, and resource release.

The utilization of an ECS instance, denoted as $U_{ECS}$, reflects the proportion of time during which the ECS is actively serving over its entire lifecycle, and is defined as:
\[
U_{ECS} = T_{service} / (T_{out} + T_{service} + T_{shrink}),
\]
where $T_{out}$, $T_{service}$, and $T_{shrink}$ denote the scale-out time, service time, and shrink time, respectively, as illustrated in Figure \ref{fig:life}.
To improve the overall resource utilization of ECS instances, in addition to extending the effective service time $T_{service}$, it is more critical to compress the scaling time and shrinking time, thereby increasing the proportion of the service phase within the entire lifecycle.

\section{Adaptive Quota Allocation}
\label{sec:quota}

FuxiElastic aims to enable fair, fast resource allocation with high cluster resource utilization by combining a red-black tree based max–min fairness algorithm, adaptive \texttt{MaxQuota} recommendation, and automatic quota adjustment.

\subsection{Max-Min Fairness with Red-Black Tree}

\stitle{Weighted Max--Min Fairness.}
FuxiElastic adopts a weighted max--min fairness algorithm~\cite{tassiulas2002maxmin} to allocate resources fairly across tenants while respecting \texttt{MinQuota} and \texttt{MaxQuota}. Allocation is performed independently for each resource type (e.g. CPU, memory, and GPU). User priorities are encoded as quota weights (\texttt{Ratio}), enabling proportional resource sharing under contention while preventing starvation.

\begin{figure}[t]
  \centering
  \includegraphics[width=0.95\columnwidth]{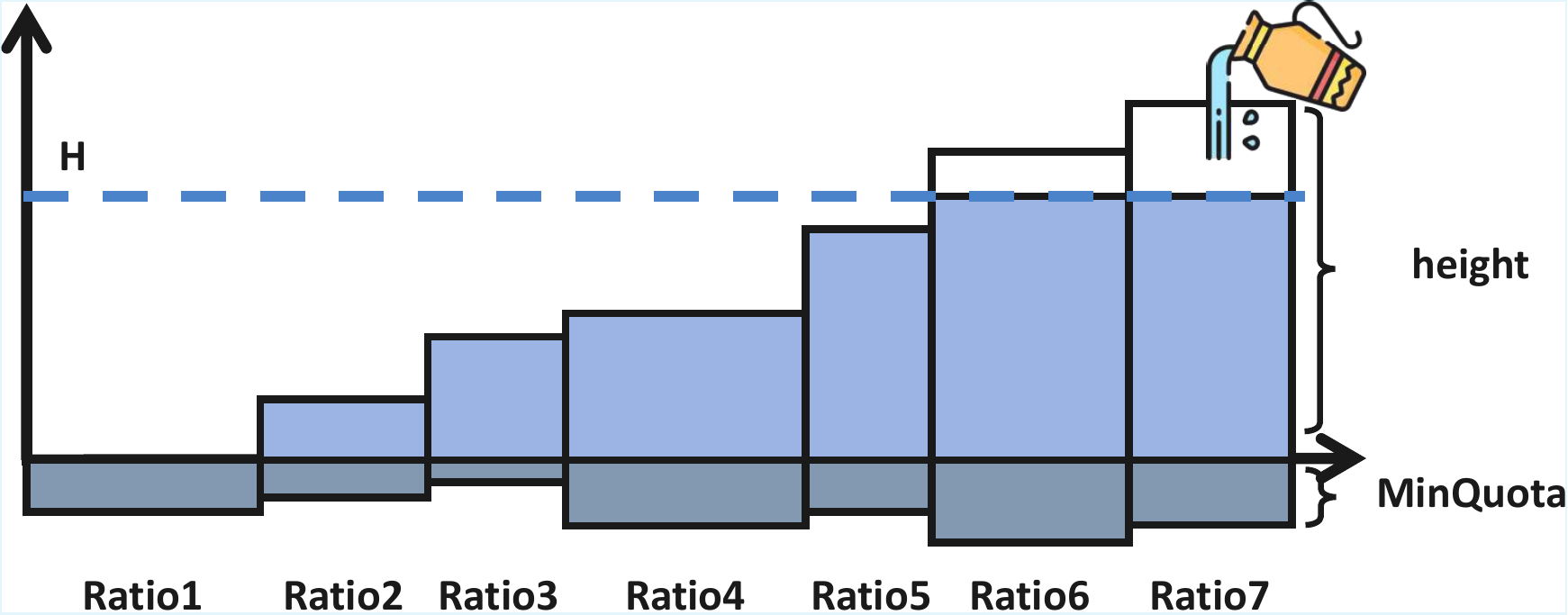}
  \caption{Schematic illustration of the water filling model for resource allocation. Each rectangle area represents a user's quota, with its width along the x-axis equal to the \texttt{Ratio}, indicating the priority weight in resource allocation.}
  \label{fig:water}
\end{figure}

\stitle{Scenario Abstraction.}
As illustrated in Figure~\ref{fig:water}, we interpret weighted max--min allocation as a water-filling process, where each user is modeled as a bucket with base width proportional to its \texttt{Ratio}. \texttt{MinQuota} lies below the x-axis, while the allocatable capacity above corresponds to $(\texttt{MaxQuota} - \texttt{MinQuota}) / \texttt{Ratio}$. Resources are uniformly poured to raise the water level; once a bucket is saturated, excess resources are redistributed to remaining unsaturated buckets until all resources are exhausted.

\stitle{Red-Black Tree Based Binary Search Algorithm.}
Due to the large number of users and dynamic demand fluctuations, FuxiElastic uses red-black trees to enable efficient resource allocation. 
For a single resource dimension, FuxiElastic creates a red-black tree node for each user to represent its demand. 
The \texttt{height} of user $i$'s node (or bucket) is denoted by $h_i = R_i^\text{request} / \rho_i$, where $R_i^\text{request} = 
\texttt{MaxQuota}_i - \texttt{MinQuota}_i$, and the tree is ordered by $h_i$.
Each node $i$ stores the aggregate resource request ($R^{\text{request}}_{i,left}, R^{\text{request}}_{i, right}$) and total weight ($\rho_{i, left}, \rho_{i, right}$) of its left and right subtrees, respectively.
The water-filling process ultimately determines a water level $H$ such that all users with saturation height $h_i \leq H$ receive their full requested quota. 
The red-black tree based water-filling model starts from the root node and performs a binary search to find the maximum feasible height $h_{max}$ that satisfies the condition ($h_{max} \leq H$).
\squishlist

\item \textit{Remaining Resource Computation}. 
The system first guarantees each user's \texttt{MinQuota}, then computes allocatable capacity as the remaining resources after subtracting the aggregate \texttt{MinQuota} from $R^{\text{total}}$.

\item \textit{Water-Level Search}. 
To determine a fair and efficient resource allocation above the guaranteed minimum, we adopt a water-filling model. For any candidate water level $h_i$, the total required resources to raise users to this level can be expressed as:
$
R_i^\text{fill} = R^\text{request}_{i,left} + h_i \times \rho_{i,right}.
$
We then search for the maximum feasible water level such that the total allocated resources do not exceed the remaining capacity. 
If the required resources exceed the available budget, a lower water level is considered (analyzing left subtree root); otherwise, a higher level is explored (analyzing right subtree root).
This process continues until the water level $h_{\max}$ is identified.

\item \textit{Final Allocation}. 
After determining the maximal feasible water level $h_{\max}$, resources are allocated in two steps: (1) each user $i$ receives $h_{\max} \times \rho_i$ units of resources; (2) any remaining resource capacity is evenly distributed among users whose demands have not yet been fully satisfied.

\squishend

The red-black-tree-based water-filling model quickly identifies the critical saturation group through binary search, reducing the water-level search complexity to $O(\log N)$ while maintaining good scalability as the number of users increases.

\subsection{Adaptive MaxQuota Recommendation}

Static \texttt{MaxQuota} settings are ineffective for dynamic workloads: too low quotas fail to meet user demand, while too high quotas cause resource abuse or low utilization. We therefore propose an adaptive \texttt{MaxQuota} recommendation based on historical usage, improving resource and quota utilization while preserving stability and fairness.

For a \texttt{Postpaid} user $i$, FuxiElastic recommends a daily \texttt{MaxQuota} for each resource dimension (CPU or memory) as
\[
\texttt{MaxQuota}_i^\text{rec} = \max\left(U^{\text{avg}}_i,\, U^{\text{peak}}_i\right),
\]
where 
$
U^{\text{avg}}_i = \frac{1}{7} \sum_{t=1}^{7} R^\text{used}_{i}(t)
$
is the 7-day average usage, and $U^{\text{peak}}_i$ is the third-highest usage over the past 7 days, i.e., the 3rd largest value in $\{R^\text{used}_{i}(1), \dots, R^\text{used}_{i}(7)\}$. Here, $R^\text{used}_{i}(t)$ denotes the amount of the resource requested by user $i$ on day $t$.
This average-plus-peak strategy captures both steady-state demand and occasional bursts while filtering out rare outliers, providing a robust basis for setting the user quota.

\subsection{Automatic Quota Adjustment}
\label{sec:autoscale}

To improve cloud resource flexibility, cost efficiency, and automation while addressing the limitations of existing modes such as \texttt{Prepaid} (waste-prone), \texttt{Adhoc} (manual and slow), and \texttt{Postpaid} (best-effort, with no resource guarantees), we propose \texttt{AutoScale}, which uses real-time inventory checks to automatically adjust resources according to job load within a user-defined \texttt{AutoScale QuotaLimit}.

\stitle{AutoScale Design.}
FuxiElastic implements an automatic quota adjustment mechanism that dynamically adjusts resource allocation based on real-time job demands. When a user configures an \texttt{AutoScale QuotaLimit}, it specifies the maximum additional resources that can be elastically allocated beyond the user's \texttt{MaxQuota}. Upon receiving the configuration, the system first performs an inventory check (Section~\ref{sec: workflow}) to verify whether the requested quota can be supported by current cluster resources.

After a job is submitted, FuxiElastic computes the user's actual allocatable resources (\texttt{Runtime Resource}) using a water-filling model based on real-time demands. To better support high-demand workloads, \texttt{AutoScale} users are assigned enhanced allocation priority by multiplying their water-filling weight (\texttt{Ratio}) with a system-defined expansion factor \texttt{Expand}. Therefore, users with higher \texttt{Ratio} values receive more resources during \texttt{Runtime Resource} computation.

\section{Efficient Resource Scaling}
\label{sec:elastic}

This chapter presents adaptive resource scaling, fast ECS scaling, ECS utilization optimization, and elastic support for distributed computations such as data shuffle.

\subsection{Adaptive Resource Scaling}
\label{sec:two stage}

\begin{figure}[t]
  \centering
  \includegraphics[width=0.85\columnwidth]{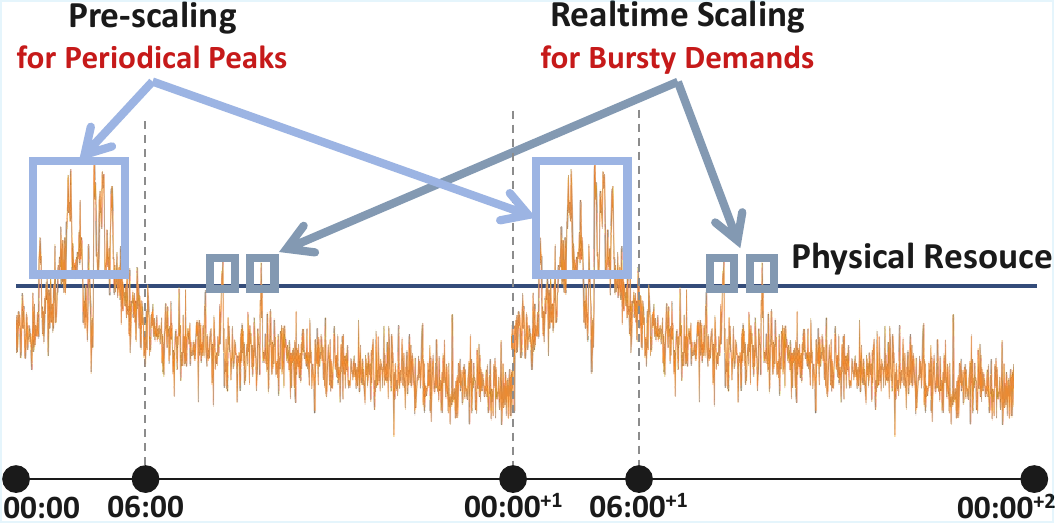}
  \caption{The relationship between request cycles and physical resource levels in our serverless clusters. Pre-scaling and real-time scaling are used to ensure requests are met.}
  \label{fig:usage}
\end{figure}

As shown in Figure \ref{fig:usage}, FuxiElastic combines pre-scaling and real-time scaling to handle periodic and bursty workloads. 
By decoupling predictable capacity provisioning from rapid elastic reactions, the two stages operate at different time scales and serve distinct objectives.

\stitle{Stage I: Pre-scaling (Baseline Capacity Provisioning).}
Pre-scaling operates at an hourly time scale to establish a capacity baseline before predictable workload surges. Using the past five days of \texttt{MinQuota} guarantees and on-demand usage statistics, FuxiElastic predicts baseline capacity through minute-level sliding-window smoothing. ECS resources are then proactively provisioned during expected peak periods (e.g., 00:00–06:00, when on-demand request volumes peak) to absorb anticipated demand, reducing scaling latency and over-provisioning.

\stitle{Stage II: Real-time Scaling (Reactive Elasticity).}
Real-time scaling operates at a minute-level time scale to handle bursty and unpredictable demand. When requests persistently exceed available capacity, FuxiElastic provisions additional ECS resources; when demand remains below capacity, the extra resources are reclaimed. Hysteresis thresholds are applied to prevent scaling oscillations and ensure stability.

\subsection{Fast ECS Scaling}
\label{sec:fast scaling}

\stitle{Fast Scaling Based on Snapshot Images.} 
Traditional cluster automation systems (e.g., Autopilot \cite{isard2007autopilot}) rely on conservative scaling procedures, resulting in hour-level scaling latency that cannot satisfy bursty and latency-sensitive serverless workloads. To address this, FuxiElastic introduces a fast scaling mechanism based on pre-built snapshot images, shifting environment configuration and service deployment to the image construction phase and minimizing runtime initialization. As summarized in Table~\ref{tab:Scaling Steps}, FuxiElastic extracts image-friendly operations and reorganizes the scaling workflow.

\squishlist

\item \textit{Image-Friendly Steps}: These include operating system configuration, file systems, application binaries, dependency libraries, and basic startup logic. Since these steps exhibit high environmental determinism, they can be pre-packaged into standardized images in advance, thereby avoiding repeated execution during scaling.

\item \textit{Runtime-Critical Steps}: 
These operations include identity allocation, network attachment, health checks, cluster registration, and traffic integration. Since they depend on instance-specific metadata and real-time cluster topology, they must be performed at startup. Traditional systems execute full validation serially, introducing significant latency. FuxiElastic minimizes this overhead by retaining only scheduling-critical checks (e.g., network connectivity and agent liveness), while deferring non-critical validations asynchronously. Critical checks are performed in parallel whenever possible. Once core self-checks are complete, instances are immediately registered in the cluster, allowing deeper validation and traffic integration to overlap with early-stage scheduling.

\squishend

\begin{table}[]
\caption{Scaling steps in classical cluster automation systems and their image friendliness.}
\label{tab:Scaling Steps}
\resizebox{\linewidth}{!}{%
\setlength{\tabcolsep}{10pt}
\begin{tabular}{llc}
\hline
\rowcolor[HTML]{F7F8FC}
\multicolumn{1}{c}{\textbf{Phase}}       & \multicolumn{1}{c}{\textbf{Operation}} & \textbf{Image Friendly} \\ \hline
\multirow{4}{*}{Provisioning}   & OS \& System Configuration    & $\checkmark$        \\
                                & Management Agents             & $\checkmark$        \\
                                & Runtime Environment           & $\checkmark$        \\
                                & Disk \& Filesystem Setup      & $\checkmark$        \\ \hline
\multirow{3}{*}{Service Setup}  & Application Binaries          & $\checkmark$        \\
                                & Libraries \& Dependencies     & $\checkmark$        \\
                                & Startup Logic                 & $\checkmark$        \\ \hline
\multirow{2}{*}{Initialization} & Identity \& Networking        & $\times$        \\
                                & Health \& Resource Checks     & $\times$        \\ \hline
\multirow{2}{*}{Integration}    & State Registration            & $\times$        \\
                                & Scheduling \& Traffic         & $\times$        \\ \hline
\end{tabular}
}
\end{table}

\stitle{Staged Fine-grained Scaling.}
Serverless clusters host heterogeneous workloads, some of which depend on specialized components that cannot be pre-built into images and require costly runtime initialization. For example, user-defined function (UDF) jobs rely on secure containers for isolation, whose deployment may take tens of seconds. Including such components in the critical scaling path would significantly increase scaling latency. To address this, FuxiElastic introduces a staged fine-grained scaling mechanism that decouples basic resource provisioning from heavyweight component initialization and divides scaling into two coordinated phases:

\squishlist

\item \textit{Base Image Provisioning.} Upon receiving a scaling trigger, FuxiElastic launches ECS instances based on lightweight snapshot images. These images only include the core OS, the system components, the networking stack, and a basic workload runtime. Such base instances can immediately accept and execute most pending tasks, enabling rapid absorption of workload bursts.

\item \textit{Runtime-dependent Component Construction.} For workloads that depend on specific components (e.g., UDF jobs requiring secure containers), FuxiElastic asynchronously triggers the construction of heavyweight runtime components while instances are being launched. This process runs in parallel with early-stage task scheduling rather than blocking the scaling workflow.

\squishend

\subsection{Efficient ECS Utilization}

\stitle{Limitations of Current Elastic Scaling.}
Current ECS-based scaling is inefficient under dynamic workloads. Due to scale-out and scale-in latency, many ECS instances are reclaimed before becoming schedulable, wasting resources. In our clusters, some ECS instances spend over 80\% of their lifecycles on non-productive operations such as provisioning, draining, and synchronization. Beyond reducing provisioning latency (Section~\ref{sec:fast scaling}), we further improve ECS utilization through liveness guarantees and request smoothing.

\stitle{Minimum Lifetime Enforcement for ECS Instances.}
Newly created instances are enforced to remain alive for a minimum lifetime (e.g., 20 minutes), during which scaling-in is prohibited.
This ensures each instance fully experiences the lifecycle stages—scheduling entry, task execution, and graceful exit. The policy is implemented by the 
\textsf{Expand Service} of FuxiElastic, using lightweight timestamp-based logic to enhance scale-in control conditions. It guarantees effectiveness while decoupling from upper-layer schedulers, significantly reducing wasteful resource expenditure.

\stitle{Exponential Smoothing of Resource Request.}
To suppress short-term bursty user demand spikes, per-second resource requests of user jobs are aggregated into minute-granularity averages to form a baseline time series $ S(t) $. A smoothing coefficient $ \alpha \in (0,1) $ is introduced to recursively compute the smoothed request value:
$
R^\text{request}(t) = (1 - \alpha) \cdot R^\text{request}(t-1) + \alpha \cdot S(t).
$
The scaling decision $R^{\text{scaling}}(t)$ is based on the maximum value in the recent 10-minute window:
\[
R^{\text{scaling}}(t) = \max_{m=0}^{9} R^\text{request}(t-m)
\]
This design preserves reasonable elasticity to handle legitimate bursts (via windowed max), while effectively filtering out transient jitter (via exponential smoothing and temporal aggregation), thereby reducing both the frequency and total volume of unnecessary resource scaling events.

\subsection{Elastic Shuffle Support}

\begin{figure}[t]
  \centering
  \includegraphics[width=1\columnwidth]{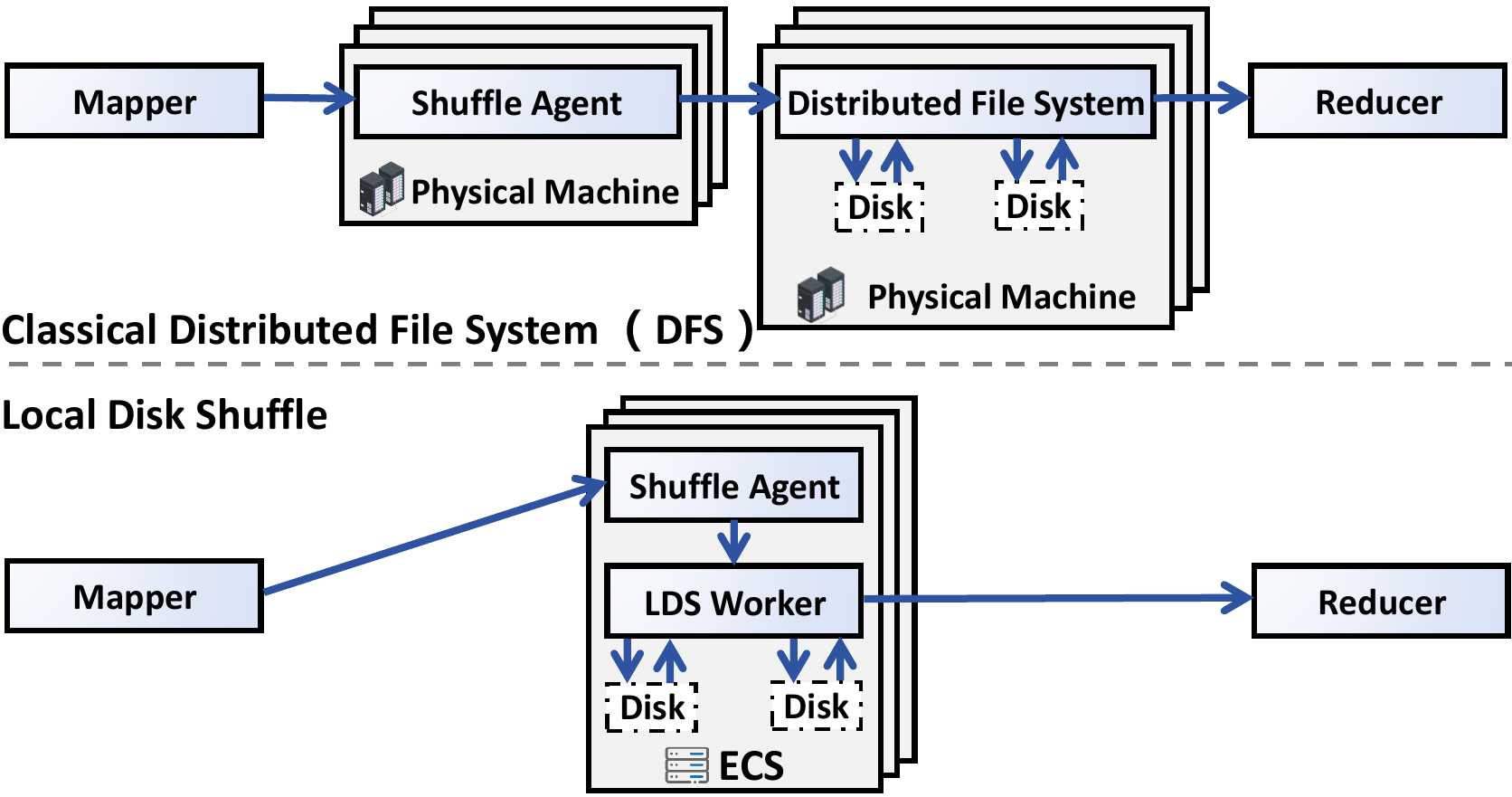}
  \caption{Comparison between classical distributed file system (DFS) mode and Local Disk Shuffle (LDS) mode.}
  \label{fig:LDS}
\end{figure}

Shuffle is a critical data exchange stage in distributed computing, and its performance directly affects job completion time. Existing elastic scaling mechanisms primarily expand compute resources (CPU and memory), while Shuffle data still relies on shared DFS, creating a mismatch between compute and I/O capacity. As shown in Figure~\ref{fig:LDS}, DFS bandwidth bottlenecks and centralized access patterns limit Shuffle scalability. When large-scale jobs concurrently trigger Shuffle operations, the shared DFS can experience network hotspots, resource contention, and amplified cross-rack traffic, reducing scaling efficiency and potentially causing cross-tenant interference that affects job stability and SLA guarantees.

\stitle{Local Disk Shuffle Mechanism.}
To address the Shuffle scalability bottleneck, FuxiElastic introduces Local Disk Shuffle (LDS), as shown in Figure~\ref{fig:LDS}. During ECS scale-out, newly added nodes are equipped with local SSDs and lightweight LDS Workers, allowing a portion of Shuffle data to be stored directly on local disks. This enables Shuffle storage capacity to scale with compute resources while reducing dependence on DFS. LDS provides three key benefits: (1) \textit{Scalable I/O capacity:} it leverages the local storage and bandwidth resources of newly added ECS nodes to alleviate the centralized bottleneck of shared DFS; (2) \textit{Reduced Shuffle overhead:} it minimizes remote DFS accesses, cross-rack transfers, and network hotspots by keeping more data traffic within the cloud network; (3) \textit{Improved isolation and stability:} by decoupling part of Shuffle traffic from the shared DFS, LDS reduces performance interference among tenants and improves SLA guarantees for high-priority workloads.

\section{Proactive SLA Guarantee}
\label{sec:sla}

FuxiElastic proactively guarantees users’ resource SLAs by defining metrics based on quota satisfaction and providing tiered guarantees under normal operation. It employs an SLA-aware overselling mechanism to improve utilization while preserving user experience and dynamically compensates users in real time during cluster or task failures to maintain SLAs.

\subsection{Measuring SLA Compliance}

FuxiElastic proposes a quota satisfaction based metric to measure whether the resources provided by the system meet user requests over a given time period.
Data samples are collected at regular intervals for system monitoring, typically every minute. 
For \( n \) sampled time points within a measurement window, the quota satisfaction \( Q_{SLA} \) is computed as:
\[
Q_{SLA} = \frac{1}{n} \sum_{t=1}^{n} u_i(t)
\]
where \( u_i(t) \) indicates the quota satisfaction status of user $i$ at the \( t \)-th sampled data point: \( u_i(t) = 1 \) if the resource allocation is sufficient, and \( u_i(t) = 0 \) otherwise. The precise definition is as follows:
\[
u_i(t) =
\begin{cases}
1, & R_i^{\text{alloc}}(t) = 0 \quad \text{or} \quad R_i^{\text{avail}}(t) \geq (1 - \varepsilon) \cdot R_i^{\text{alloc}}(t) \\
0, & \text{otherwise}
\end{cases}
\]

Here, \( R_i^{\text{avail}}(t) \) denotes the resources provided to user $i$ at sample time point \( t \) 
, and \( R^{\text{alloc}}_i(t) \) denotes the amount of resources the system should allocate to the user $i$ at sample time point \( t \). The parameter \( \varepsilon \) represents the allowed relative fluctuation tolerance, which FuxiElastic typically sets to 0.05.
Let \( R^{\text{request}}_i(t) \) denote the user $i$'s requested resource amount at sample time point \( t \). Then:
\squishlist
    \item For \texttt{Postpaid} mode of on-demand users,
    $
    R^{\text{alloc}}_i(t) = \min\big(R^{\text{request}}_i(t),\ \texttt{MaxQuota}_i\big),
    $
    meaning the allocated amount is the smaller of the requested amount and the \texttt{MaxQuota}.
    
    \item For \texttt{Prepaid}, \texttt{Adhoc} and \texttt{AutoScale} of reserved-resource users,
    $
    R^{\text{alloc}}_i(t) = \min\big(R^{\text{request}}_i(t),\ \texttt{MinQuota}_i\big),
    $
    meaning the allocated amount is the smaller of the requested amount and the \texttt{MinQuota}.
\squishend

We provide differentiated SLA commitments based on user types: a 99.99\% availability guarantee for \texttt{reserved-resource} users, ensuring stringent resource reliability, and best-effort service guarantees (usually >95\%) for on-demand users.

\subsection{SLA-Aware Overselling}
\label{sec:overselling}

In multi-tenant serverless clusters, jobs often declare resource upper bounds that significantly exceed their actual usage, leaving substantial allocated resources idle. 
The overselling mechanism exploits this gap by reclaiming unconsumed resources and returning them to the schedulable pool, thereby satisfying more user quota demands without additional resource scaling and improving overall resource utilization.

\stitle{Overselling Policy.}
To mitigate stability risks (e.g., cluster resource exhaustion and potential violations of user SLAs)
caused by sudden spikes in resource demand, FuxiElastic adopts a dual-limitation model that combines \emph{history-based constraints} and \emph{runtime-based constraints} to calculate the safely exploitable overselling capacity.  
Let the physical resource capacity of machine $m$ be $R^\text{machine}_{m}$, 
the average resource utilization of the machine in the same historical period be $\gamma_{history}$, 
and the system-configured safety upper limit be $\gamma_{safe}$ (typically $0.65\sim0.80$). 
Then, the safely releasable margin based on historical statistics $R^\text{history}_{m}$ is defined as:
\[
R^\text{history}_{m} = \max(0, R^\text{machine}_{m} \cdot (\gamma_{safe} - \gamma_{history})).
\]

Meanwhile, the system continuously monitors the current resource requests and actual usage on each machine during runtime. Let $R^\text{plan}_m$ denote the currently scheduled resources and $R^\text{used}_m$ denote the real-time resource usage on machine $m$. The difference $(R^\text{plan}_m - R^\text{used}_m)$ represents the currently observable resource gap. 
Considering instantaneous fluctuation risks, a conservative overselling ratio $\beta \in (0,1]$ is introduced (commonly set to 0.5). The exploitable runtime resource is then defined as:
$
R^\text{gap}_m = \beta \cdot (R^\text{plan}_m - R^\text{used}_m).
$

Finally, the overselling capacity reported on machine $m$ is the minimum of the two limits:
$
R^\text{over}_m = \max(0, \min(R^\text{history}_m, \\ R^\text{gap}_m))
$.
The effective available resources reported by a single machine are:
$
R^\text{expand}_m = R^\text{machine}_m + R^\text{over}_m
$.
It should be noted that overselling resources are only actually scheduled when $R^\text{plan}_m \approx R^\text{machine}_m$, i.e., the machine's resources are “fully booked” at the scheduling level. This avoids introducing unnecessary overselling when resources are still sufficient. This design ensures that: 
(1) Overselling does not exceed the safety boundaries derived from long-term statistics;
(2) Overselling is only used to fill the gap where planned resources are full but actually unused;
(3) The supply of resources to normal jobs remains strictly controlled.

\stitle{SLA Assurance.}
The overselling mechanism integrates real-time monitoring and risk control. When resource utilization approaches safety thresholds (e.g., CPU > 70\%), the system limits overselling, and triggers node draining when critical thresholds are reached (e.g., CPU > 80\%). It applies resource-specific control strategies for CPU, memory, and disk I/O, and dynamically adjusts the overselling ratio based on SLA status to ensure system stability.

\subsection{Proactive Resource Compensation}

With the widespread adoption of cloud computing, node failures and performance degradation are common, requiring stable job completion under failures in addition to service availability. We propose a proactive resource compensation mechanism for cluster- and task-level recovery.

\stitle{Cluster-level Failure Compensation.}
FuxiElastic adopts an SLA-guaranteed resource compensation mechanism: upon failure, the system automatically calculates the compensation amount based on the expected job digestion time and the user’s lost computational capacity, enabling rapid processing of pending requests after failure.
The resource compensation workflow consists of the following steps:

\squishlist

\item \textit{Failure Detection and Impact Assessment.} The system determines the scope and duration \( T_{fail} \) of the failure, and collects the current state of each user quota, including their \texttt{MinQuota} and \texttt{MaxQuota} configurations as well as currently pending jobs.

\item \textit{Lost Resource Calculation.} 
The resource loss of user \(i\) during a failure period $L_i$ is computed as
$L_i = \texttt{MinQuota}_i \times T_{fail}$,
where \(\texttt{MinQuota}_i\) is the minimum guaranteed quota of the user and \(T_{{fail}}\) is the failure duration. This formulation ensures accurate accounting of baseline resource loss.

\item \textit{Expected Recovery Time Estimation.} 
The expected digestion time after recovery is
\[
T_{digest} = R^{\text{used}} \times T_{fail} / (R^{\text{total}} - R^{\text{used}} + R^{\text{ECS}}),
\]
where \(R^{\text{used}}\) is the daily resource usage, \(R^{\text{total}}\) the total cluster capacity, \(R^{\text{ECS}}\) the additional procurable resources.

\item \textit{User Quota Compensation Calculation.} Compute the compensation resource amount \( C_i \) required for user \( i \). The formula is:
\[
C_i = \min\left( \min(\phi \times \texttt{MaxQuota}_i, R^{\text{limit}}), D_i \right),
\]
where \( \phi \) is a coefficient (default value: 10), indicating how many times the system is willing to allocate resources for compensation relative to normal demand. \( R^{\text{limit}} \) 
is the compensation constraint for each quota, representing the compensation upper bound per quota (e.g., CPU cap at 10,000 cores) and preventing excessive compensation from affecting other users. \( D_i \) is the actual resource demand calculated based on real-time conditions: 
\[
D_i = \min \left(
    L_{i} / T_{digest},\ 
    \min\left( \sum R^\text{request}_{i,New},\ \texttt{MinQuota}_i \right) +
\right.
\]
\vspace{-10pt}
\[
    \sum \min\left( \texttt{MaxQuota}_i,\ R^\text{request}_{i,Delayed} \right) + 
\]
\vspace{-10pt}
\[
    \left.
    \sum \min\left( \texttt{MaxQuota}_i,\ R^\text{request}_{i,DuringFault} \right) - \texttt{MinQuota}_i
\right).
\]
Let $\mathcal{A}$ and $\mathcal{B}$ denote the first and second terms inside the $min$ in the $D_i$ formula, respectively. Here, $\mathcal{A}$ is the resources needed to complete user requests within $T_{\text{digest}}$, while $\mathcal{B}$ is the resources for user $i$ to accelerate newly submitted, backlogged and fault-period requests, denoted by $R^{\text{request}}_{i,\text{New}}$, $R^{\text{request}}_{i,\text{Delayed}}$, and $R^{\text{request}}_{i,\text{DuringFault}}$. 
Thus, $D_i = \min(\mathcal{A}, \mathcal{B})$ captures the actual resource demand that offsets the user's loss, and the final compensation $C_i$ further constrains $D_i$ with the per-quota upper bound to prevent excessive compensation from affecting other users.

\item \textit{Resource Procurement and Allocation.} 
Based on the compensation demand, the system provisions additional ECS resources to cover aggregate quota deficits beyond cluster capacity. Allocation follows the \texttt{Runtime Resource} determined by the \textsf{Quota Controller} (Section~\ref{sec: workflow}), with compensated resources added to original quotas.

\item \textit{Compensation Management.} 
Compensation resources are provided for the expected duration \(T_{digest}\) and continue until the user’s lost computational capacity is fully restored.

\squishend

\stitle{Task-level Failure Compensation.}
Beyond compensating for cluster-induced job interruptions, FuxiElastic also addresses resource waste and under-fulfillment caused by systemic factors. Through root-cause analysis, failures attributed to system issues such as OOM errors, excessive worker restarts, task preemption, or traffic control policies are compensated according to the amount of resources consumed upon re-execution. Additionally, when resource contention and scaling delays result in lower-than-expected allocations, FuxiElastic proactively compensates users in subsequent executions to preserve user experience and fairness.
\section{Evaluation}

To protect tenant business information and avoid interference between experimental and production environments, we evaluate FuxiElastic on a production-grade test cluster with 114 heterogeneous nodes, 5,370 CPU cores, 21 TB of memory, and tens of thousands of user quotas.

\begin{table}[t]
\caption{Quota allocation time overhead (per allocation) of progressive filling, Volcano-like and red-black tree based methods under different quota scales.}
\label{tab:quota allocation time}
\resizebox{\linewidth}{!}{%
\setlength{\tabcolsep}{8pt}
\begin{tabular}{lccc}
\hline
\rowcolor[HTML]{F7F8FC}
\multicolumn{1}{c}{\textbf{Scale}}  & \multicolumn{1}{c}{\textbf{Progressive Filling}} & \multicolumn{1}{c}{\textbf{Volcano-like}} & \multicolumn{1}{c}{\textbf{Red-Black Tree}} \\ \hline
10     & 479 ns & 412 ns & 134 ns     \\
100    & 4.85 µs & 4.84 µs & 836 ns    \\
1,000  & 60.6 µs & 80.0 µs & 8.29 µs   \\
10,000  & 813 µs & 1.36 ms & 96.1 µs   \\
100,000 & 8.93 ms & 18.88 ms & 1.13 ms \\ \hline
\end{tabular}
}
\end{table}

\subsection{Quota Allocation Evaluation}

\stitle{Time Efficiency of Quota Allocation.}
We compare the time overhead of FuxiElastic's \textit{red--black tree based algorithm} with progressive filling \cite{nace2008max} and Volcano-like algorithms under different quota scales. Progressive filling iteratively allocates equal increments to unsatisfied quotas, while Volcano-like algorithms implement Dominant Resource Fairness (DRF) \cite{ghodsi2011dominant}. Since quota reallocation is triggered by demand or capacity changes, the efficiency is critical for system responsiveness.

Table~\ref{tab:quota allocation time} shows that the \textit{red--black tree based algorithm} maintains low latency across quota scales. By replacing repeated global traversals with $O(\log N)$ tree operations for quota selection, it significantly reduces overhead compared with Progressive Filling and Volcano-like methods. Although all approaches exhibit near-linear growth due to the unavoidable $O(N)$ quota assignment cost, our method achieves 8.18$\times$ and 15.43$\times$ lower latency than Progressive Filling and Volcano-like methods at large scales, enabling 8--15$\times$ more frequent quota updates for real-time resource adaptation.

\stitle{Exploring the Advantages of AutoScale.}
We compare \texttt{AutoScale} with \texttt{Prepaid}-based schemes under three configurations: Pure \texttt{Prepaid} (100~CU), \texttt{Prepaid+Adhoc} (50~CU + up to 50~CU on-demand), and \texttt{Prepaid+AutoScale} (50~CU + 50~CU elastic upper bound). All schemes provide identical E2E execution time and request fulfillment. Experiments use three 60-minute workloads: HighLoad (80--120~CU), PeriodicLoad (45--50~CU and 95--100~CU alternating every 10 min), and RandomLoad (0--100~CU). Normalized unit costs are 1 for \texttt{Postpaid}, 1.512 for \texttt{Adhoc}, and 1.728 for \texttt{AutoScale}.

\begin{figure}[t]
  \centering
  \includegraphics[width=1\columnwidth]{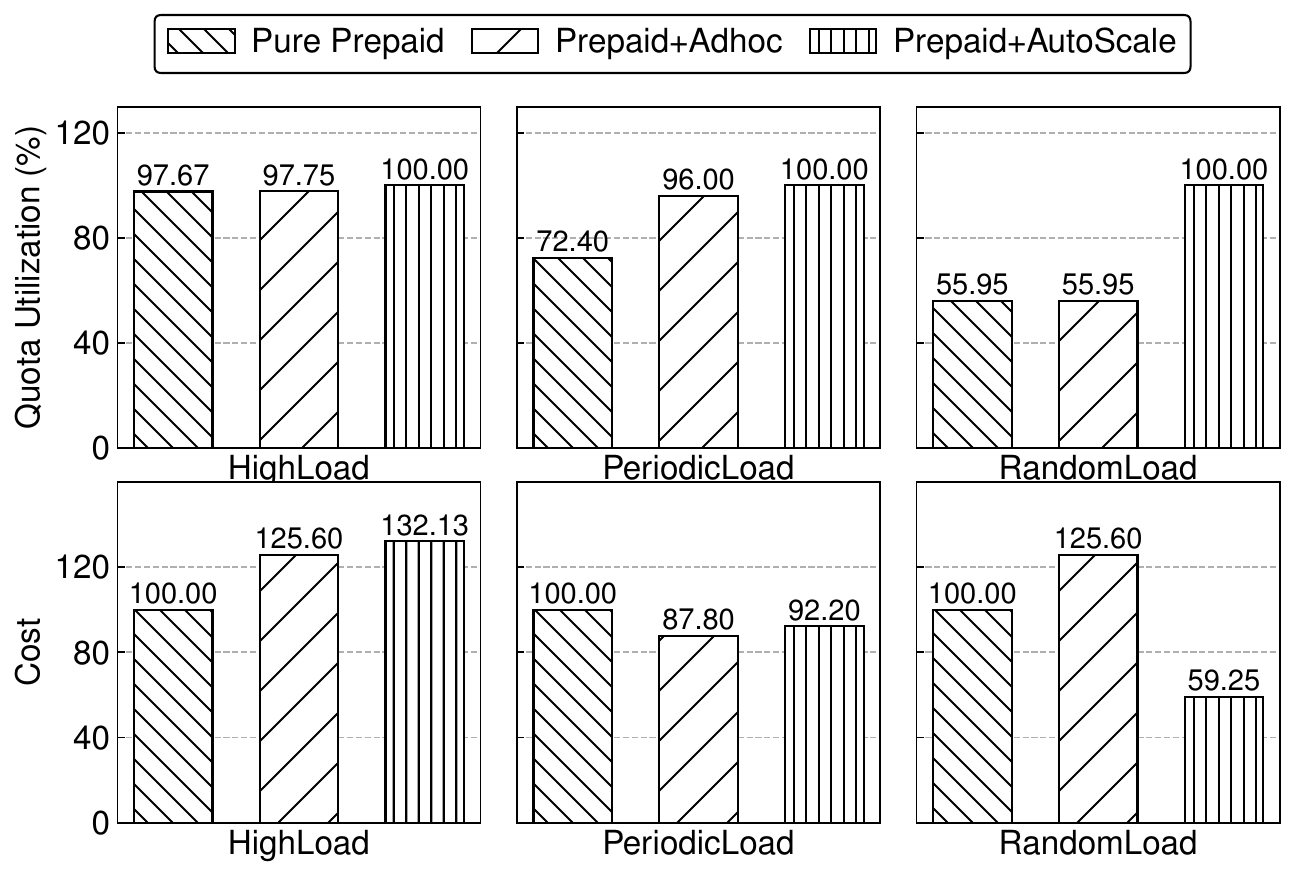}
  \caption{Quota utilization and cost under HighLoad, PeriodicLoad, and RandomLoad workloads with identical E2E execution time and request fulfillment.}
  \label{fig:Prepaid+AutoScale}
\end{figure}

Figure~\ref{fig:Prepaid+AutoScale} shows that the optimal strategy depends on workload characteristics. Pure \texttt{Prepaid} performs best under HighLoad, \texttt{Prepaid}+\texttt{Adhoc} offers the best cost-performance under PeriodicLoad, and \texttt{Prepaid}+\texttt{AutoScale} achieves the best overall performance under RandomLoad by closely tracking demand fluctuations. Overall, \texttt{AutoScale} effectively balances resource utilization and cost for dynamic workloads.

\begin{table}[t]
\caption{Adaptive MaxQuota Recommendation vs. fixed MaxQuota policies under different \texttt{Postpaid} request scenarios. RU and RF denote resource utilization and request fulfillment, respectively.}
\label{tab:my-table}
\renewcommand{\arraystretch}{1}  %
\resizebox{\linewidth}{!}{%
\setlength{\tabcolsep}{14pt}
\begin{tabular}{cccc}
\hline
\rowcolor[HTML]{F7F8FC}
\textbf{Scenario} & \textbf{Scheme} & \textbf{RU (\%)} & \textbf{RF (\%)} \\ \hline
\multirow{2}{*}{Periodic-Fluctuation} & Fixed 300CU  & 42.1 & 40.7  \\
                    & Adaptive     & 86.4 & 95.8  \\ \hline
\multirow{2}{*}{Large-Long-Running} & Fixed 2000CU & 94.8 & 60.2  \\
                    & Adaptive     & 94.8 & 84.9  \\ \hline
\multirow{2}{*}{Stable-Low-Peaks} & Average      & 75.9 & 64.0  \\
                    & Adaptive     & 94.8 & 100.0 \\ \hline
\multirow{2}{*}{Stable-High-Peaks} & Top3         & 71.6 & 82.0  \\
                    & Adaptive     & 94.4 & 85.6  \\ \hline
\end{tabular}
}
\end{table}

\stitle{Adaptive MaxQuota Recommendation.}
We evaluate \textit{Adaptive MaxQuota Recommendation} under four mixed \texttt{Prepaid}/\texttt{Postpaid} scenarios: Periodic-Fluctuation (periodic \texttt{Postpaid} demand variation within 500–1000 CUs), Large-Long-Running (large requests with long execution times), Stable-Low-Peaks (stable demand with noticeable low peaks), and Stable-High-Peaks (stable demand with occasional high peaks). We compare against four static MaxQuota policies: fixed 300~CU, fixed 2000~CU, 7-day average demand, and 7-day peak demand (third-highest value). Cluster resource utilization (RU) and request fulfillment (RF) are used as metrics.

The results in Table \ref{tab:my-table} show that static \texttt{MaxQuota} settings cannot balance RU and RF across workloads. A low limit (300 CU) leads to unnecessary request rejection and revenue loss. A high limit (2,000 CU) improves RU but may prolong resource occupation by \texttt{Postpaid} users, making RF harder to guarantee, degrading \texttt{Prepaid} SLAs, and potentially triggering frequent ECS scaling. In contrast, \textit{Adaptive MaxQuota Recommendation} dynamically adjusts limits to demand, mitigating mismatches caused by workload fluctuations and peak variations. It improves RF without sacrificing RU, demonstrating clear advantages for hybrid-billing serverless clusters, particularly under dynamic workloads.

\subsection{Resource Scaling Evaluation}

\begin{table}[t]
\caption{Comparison of request fulfillment, scaling resource cost, and ECS utilization under different scaling mechanisms.}
\label{tab:real-time}
\renewcommand{\arraystretch}{1}  %
\resizebox{\linewidth}{!}{%
\setlength{\tabcolsep}{3pt}
\begin{tabular}{cccc}
\hline
\rowcolor[HTML]{F7F8FC}
\multicolumn{1}{c}{\textbf{Strategy}} & \textbf{Request Fulfillment} & \textbf{Resource Cost} & \textbf{ECS Utilization} \\ \hline
w/o Scaling        & 25\%   & 0 cu*h        & 0\%      \\
Manual Scaling    & 39.4\% & 112 cu*h & 31.3\% \\
Real-time Scaling & 95\%   & 48 cu*h  & 78.1\% \\ \hline
\end{tabular}
}
\end{table}

\begin{table}[t]
\caption{Improvement in ECS utilization under real workload fluctuations achieved by the request smoothing mechanism.}
\label{tab:ab}
\renewcommand{\arraystretch}{1}  %
\resizebox{\linewidth}{!}{%
\setlength{\tabcolsep}{25pt}
\begin{tabular}{lcc}
\hline
\rowcolor[HTML]{F7F8FC}
                                    \textbf{Methods} & \textbf{Shanghai-A} & \textbf{Shenzhen-B} \\ \hline
{ w/o Smoothing} & 12.7\%                                        & 9.51\%                                        \\
{ Smoothing}    & 84.4\%                                        & 82.8\%                                        \\ \hline
\end{tabular}
}
\end{table}

\begin{table}[t]
\caption{The scaling latency of five scaling approaches.}
\label{tab:fast scaling}
\renewcommand{\arraystretch}{1}  %
\resizebox{\linewidth}{!}{%
\setlength{\tabcolsep}{8pt}
\begin{tabular}{lcc}
\hline
\rowcolor[HTML]{F7F8FC}
\multicolumn{1}{c}{\textbf{Methods}} &
  \multicolumn{1}{c}{\textbf{Average Latency}} &
  \multicolumn{1}{c}{\textbf{Minimum Latency}} \\ \hline
{Classical Scaling} & 64min & 54min 24s \\
{NAS-based Scaling} & 6min 58s & 4min 9s \\
{Fast Scaling w/o Simplified} & 3min 29s & 3min 3s\\
{Fast Scaling w/o Staged}      & 2min 8s & 1min 42s\\
{FuxiElastic Fast Scaling}      & 1min 20s & 54s\\ \hline
\end{tabular}
}
\end{table}

\stitle{Real-time Scaling and Request Smoothing.}
We evaluate FuxiElastic's \textit{real-time scaling} and \textit{request smoothing} using four policies: no scaling, manual scaling, real-time scaling without smoothing, and real-time scaling with smoothing. In this resource-constrained scenario, long-running \texttt{Postpaid} jobs nearly saturate the cluster before \texttt{Prepaid} users issue 100~CU requests lasting 1,200 seconds. We evaluate \texttt{Prepaid} service guarantees and overall resource utilization.

As shown in Table~\ref{tab:real-time}, without scaling, \texttt{Postpaid} jobs monopolize resources, limiting \texttt{Prepaid} fulfillment to only 25\% with low utilization. Manual scaling partially mitigates scarcity, raising fulfillment to 39.4\%, but incurs high scaling cost (112~CU$\cdot$h) and suboptimal ECS utilization due to delayed and coarse-grained adjustments. 
In contrast, \textit{real-time scaling} increases \texttt{Prepaid} fulfillment to 95\%, reduces scaling cost to 48~CU$\cdot$h, and improves ECS utilization to 78.1\%, demonstrating its effectiveness in enhancing service quality and efficiency under severe resource constraints.

We further evaluate \textit{request smoothing} on two production clusters (Shanghai-A and Shenzhen-B) in Table~\ref{tab:ab}. Without smoothing, scaling is sensitive to transient fluctuations, leading to frequent adjustments and low ECS utilization (<15\%). With smoothing, short-term noise is filtered, excessive scaling is avoided, and ECS utilization increases to over 80\%, significantly improving cluster efficiency.

\begin{table}[t]
\caption{Results of bottleneck mitigation for Shuffle process with ECS elastic scaling.}
\label{tab:ecs shuffle}
\renewcommand{\arraystretch}{1}  %
\resizebox{\linewidth}{!}{%
\setlength{\tabcolsep}{4pt}
\begin{tabular}{llcc}
\hline
\rowcolor[HTML]{F7F8FC}
\multicolumn{1}{c}{\textbf{Execution}} & \multicolumn{1}{c}{\textbf{System Condition}} & \textbf{Bottleneck} & \textbf{Execution Time (s)} \\ \hline
E1 & No bottleneck           & None & 42  \\
E2 & Increased workload      & CU   & 173 \\
E3 & CU elasticity enabled   & I/O  & 99  \\
E4 & Disk elasticity enabled & None & 45  \\ \hline
\end{tabular}
}
\end{table}

\stitle{Fast Scaling of FuxiElastic.}
We evaluate FuxiElastic's \textit{fast ECS scaling} against Classical Scaling (similar to Autopilot~\cite{isard2007autopilot}), NAS-based Scaling, and two image-based variants that disable checking simplification or staged fine-grained scaling. As shown in Table~\ref{tab:fast scaling}, FuxiElastic reduces ECS scaling latency to around one minute, achieving a 48$\times$ speedup over Classical Scaling and over 5$\times$ over NAS-based Scaling. Ablation results further show that simplified checking and staged fine-grained scaling are both essential to reducing startup latency, enabling rapid resource provisioning under workload surges and improving serverless responsiveness.

\stitle{ECS Scaling Support for Shuffle Process.}
We evaluate the impact of \textit{ECS elastic scaling} on Shuffle bottlenecks through four scenarios: E1, a single heavy Shuffle workload with 100 CU and no significant bottleneck; E2, six concurrent jobs that saturate CU capacity; E3, scaling to 600~CU, which removes the compute bottleneck but exposes DFS I/O as the new constraint; and E4, further applying Local Disk Shuffle (LDS) to elastically expand disk resources and offload Shuffle data to disk-attached ECS instances. As shown in Table~\ref{tab:ecs shuffle}, ECS scaling alone alleviates the CU bottleneck but shifts the constraint to DFS I/O, whereas combining ECS scaling with LDS eliminates both compute and I/O bottlenecks, reducing E4's execution time to near the E1 baseline. These results demonstrate that the proposed ECS--LDS co-elasticity effectively mitigates multi-dimensional resource bottlenecks in distributed data processing.

\begin{figure}[t]
  \centering
  \includegraphics[width=1\columnwidth]{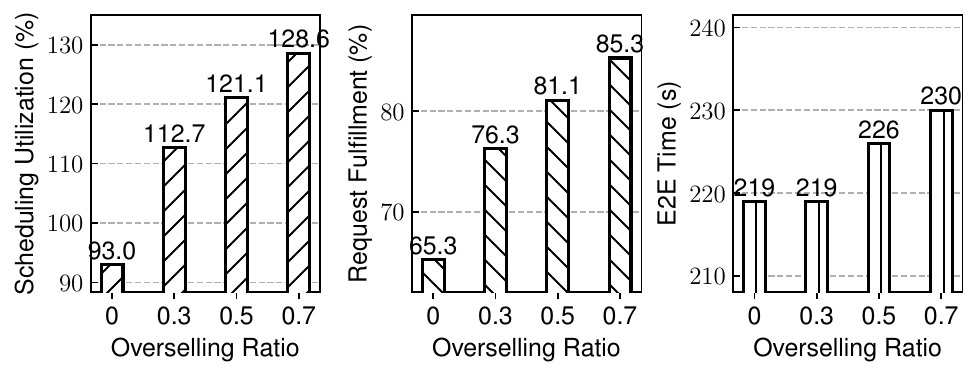}
  \caption{Performance under different overselling ratios.}
  \label{fig:Overselling with Ratio}
\end{figure}

\subsection{SLA Guarantee Evaluation}

\stitle{Overselling Experiment.}
To evaluate FuxiElastic’s \textit{overselling} mechanism, we vary the overselling ratio from 0 to 0.7. As shown in Figure~\ref{fig:Overselling with Ratio}, increasing the ratio from 0 to 0.7 raises scheduling utilization from 93\% to 128.6\% and request fulfillment from 65.3\% to 85.3\%, where utilization above 100\% indicates that sold resources exceed physical cluster capacity, which is beneficial as long as SLAs are maintained. Meanwhile, E2E execution time increases gradually, with negligible overhead at 0.3, acceptable degradation at 0.5, and significant slowdown at 0.7. These results show that moderate overselling improves resource efficiency without substantially degrading performance; accordingly, we maintain the overselling ratio around 0.5 in production to balance utilization and user experience.

\begin{table}[t]
\caption{Task end-to-end completion time (E2E latency) under different failure compensation strategies, comparing four conditions: No Failure, Failure without Compensation, and compensation with a supply duration of 1 min and 5 min. A checkmark ($\checkmark$) indicates that the task completes before the deadline, while a cross ($\times$) denotes a deadline miss.}
\label{tab:cluster-level}
\renewcommand{\arraystretch}{1}  %
\resizebox{\linewidth}{!}{%
\setlength{\tabcolsep}{5pt}
\begin{tabular}{lcccc}
\hline
\rowcolor[HTML]{F7F8FC}
\multicolumn{1}{c}{\textbf{Scenario}} & \textbf{No Failure} & \textbf{No Compensation} & \textbf{1-min} & \textbf{5-min} \\ \hline
Normal                                & 1269 {\color{green!60!black}$\checkmark$}              & 1827 {\color{red!70!black}$\times$}                   & 1284 {\color{green!60!black}$\checkmark$}                     & 1280 {\color{green!60!black}$\checkmark$}                      \\
Constrained                           & 1285 {\color{green!60!black}$\checkmark$}              & 1890 {\color{red!70!black}$\times$}                   & 1505 {\color{red!70!black}$\times$}                      & 1323 {\color{green!60!black}$\checkmark$}                      \\ \hline
\end{tabular}
}
\end{table}

\begin{table}[t]
\caption{Job end-to-end latency (seconds) under normal execution, anomaly without compensation, and anomaly with compensation in failed mid-execution and low SLA compliance scenarios.}
\label{tab:task-level}
\renewcommand{\arraystretch}{1}  %
\resizebox{\linewidth}{!}{%
\setlength{\tabcolsep}{2pt}
\begin{tabular}{lccc}
\hline
\rowcolor[HTML]{F7F8FC}
\multicolumn{1}{c}{\textbf{Scenarios}} & \textbf{Normal} & \textbf{No Compensation} & \textbf{With Compensation} \\ \hline
Failed Mid-Execution              & 318.9                     & 523.4                    & 331.7                      \\
Low SLA Compliance                & 309.2                     & 457.5                    & 310.4                      \\ \hline
\end{tabular}
}
\end{table}

\stitle{Cluster-level Failure Compensation.}
We evaluate FuxiElastic’s \textit{cluster-level failure compensation} under no failure, uncompensated failure, and compensation with 1- and 5-minute supply durations. Failures last 10 minutes, with users continuously submitting jobs under a 1500~s deadline. As shown in Table~\ref{tab:cluster-level}, uncompensated failures substantially increase E2E latency and cause deadline violations. Unconstrained compensation nearly restores no-failure performance, with shorter supply durations performing best; under constrained compensation, however, 1-minute supply is limited by the compensation cap, while 5-minute supply spreads compensation over time and achieves better recovery.

\stitle{Task-level Failure Compensation.}
FuxiElastic introduces \textit{task-level failure compensation} to mitigate SLA degradation from platform-side anomalies by compensating lost computing capacity. We evaluate its impact under mid-execution failures with job rescheduling and sustained resource contention with low SLA compliance (SLA $\approx$ 80\%). As shown in Table~\ref{tab:task-level}, without compensation, both scenarios substantially prolong execution time, with mid-execution failures increasing completion time by over 60\%. Compensation restores failure-affected jobs to near-normal completion times and offsets contention-induced delays, maintaining stable performance. Overall, \textit{task-level failure compensation} effectively mitigates anomaly impact and improves service quality.

\subsection{Production Deployment}
FuxiElastic has been deployed in production clusters of Alibaba Cloud MaxCompute, managing all on-demand tenants. Through tenant-level quota isolation and adaptive \textit{MaxQuota}, it maintains a 99.99\% SLA for reserved-resource users while achieving 99.5\%--100\% quota satisfaction for on-demand users across production clusters. A minimum instance lifetime constraint further improves ECS acquisition success from 93.95\% to 99.9\% by preventing premature instance reclamation. For elastic provisioning, FuxiElastic has scaled out approximately one million ECS instances over the past year, with 99.64\% effectively utilized, while reducing average scaling latency from several minutes to around 50 s. These results demonstrate that FuxiElastic sustains high quota satisfaction, efficient elasticity, and stable SLA performance at production scale.
\section{Insights from Practical Deployment}

\stitle{Tenant Isolation and SLA Assurance.}
In our initial design, on-demand tenants had no explicit quotas, and job rejection at submission was avoided to reduce adoption barriers. However, this allowed abnormal tenants to continuously consume shared resources, degrading resource satisfaction for other tenants and making SLA enforcement difficult. We therefore reorganized on-demand tenants into isolated quota groups and introduced usage-based hierarchical resource management to balance flexibility and resource guarantees. This design has been deployed for all on-demand tenants in Alibaba Cloud MaxCompute, achieving 99.5\%--100\% resource satisfaction across production clusters.

\stitle{Efficient Simple Lifetime Constraints.} 
The minimum lifetime policy is a coarse-grained rule that, unlike high-frequency fine-grained reactive approaches, does not attempt to predict workload changes. Instead, it simply prevents newly provisioned instances from being released too soon. This simple constraint improves the ECS acquisition success rate (the ratio of successfully created, integrated, and schedulable elastic resources to all requested resources within a measurement window) from 93.95\% to 99.9\%, while eliminating access pipeline stalls caused by premature instance termination. Our initial intuition was to rely on more sophisticated workload prediction to determine when to scale down resources. However, in practice, providing infrastructure with a guaranteed minimum operating window proved more effective than making frequent prediction-driven decisions.

\stitle{Elasticity and Resource Bottlenecks.}
Industry practice often equates elasticity with scaling compute resources, primarily CPU and memory. However, for Shuffle-intensive workloads, the bandwidth of the shared distributed file system does not scale with the number of compute nodes. As a result, the shared storage and network I/O can become bottlenecks as compute capacity expands. For Serverless workloads, effective elasticity therefore requires identifying and scaling all resource dimensions required by the workload. In particular, for Shuffle workloads, storage and network I/O capacity must scale in tandem with compute resources; otherwise, amplified cross-rack traffic and network hotspots can diminish the benefits of scaling and introduce cross-tenant interference.

\stitle{Load Management Based on Real Utilization.}
A gap often exists between theoretical resource allocation and actual physical machine load. To prevent machine overload and system instability caused by resource overselling, we implement utilization-aware feedback control at the compute node level. When the actual load of a physical machine exceeds a safe threshold, the system proactively reduces the amount of available resources reported by the node, guiding the scheduler in FuxiElastic to place fewer new tasks on that machine. This mechanism effectively balances cluster-wide load and improves overall system stability.

\section{Related Work}

Existing serverless research primarily focuses on improving resource utilization, supporting resource elasticity, and ensuring QoS, SLO, and SLA guarantees. From the perspective of real-world industrial deployments, we explore how to comprehensively enhance and optimize these aspects in the context of our production practice.

\stitle{Resource Utilization.}
Improving resource utilization remains a key challenge in serverless systems with heterogeneous resources and dynamic workloads. Prior work addresses this from multiple angles. ComboFunc~\cite{wen2024combofunc} uses cost-based greedy placement to improve fragmented resource utilization. For accelerators, Alibaba Cloud EDAS~\cite{zhao2025edas} mitigates GPU contention via parallel loading and staged release, DeepServe~\cite{hu2025deepserve} employs NPU-centric SPMD scheduling for LLM workloads, and Dilu~\cite{lv2025dilu} enhances GPU utilization through introspective elastic allocation. Beyond accelerators, FaaSMem~\cite{xu2024faasmem} improves memory efficiency with phase-aware eviction, Bilal et al.~\cite{bilal2023great} decouple resource provisioning using Bayesian optimization, and Kim et al.~\cite{kim2020automated} dynamically adjust CPU caps to reduce contention and over-provisioning.

\stitle{Resource Elasticity.}
Elastic resource provisioning is fundamental to serverless systems for handling dynamic workloads. Prior work spans compute, memory, accelerator, and storage elasticity. Genie~\cite{xiao2025genie} provides CPU and memory scaling via ML-based vCPU estimation, while PLOEA~\cite{feng2024heterogeneity} leverages GRU-based proactive elasticity for serverless workflows. ElasticFlow~\cite{gu2023elasticflow} enables deadline-aware GPU scaling for distributed training. In large-scale clouds, ByteDance’s ABase~\cite{kang2025abase} integrates predictive auto-scaling with multi-resource rescheduling, and Amazon Aurora Serverless~\cite{barnhart2024resource} supports in-place vertical scaling through Aurora Capacity Units. AsyFunc~\cite{pei2023asyfunc} adopts asymmetric function scaling for bursty workloads, and Pocket~\cite{klimovic2018pocket} facilitates elastic, low-latency data sharing via multi-tier storage provisioning.

\stitle{QoS, SLO, and SLA Guarantees.} 
Prior work covers latency-sensitive inference, workflow orchestration, and resource-efficient scheduling. Torpor \cite{yu2025torpor} improves GPU utilization and inference latency via dynamic model swapping and interference-aware scheduling. Dandelion \cite{kuchler2025unlocking} reduces cold-start latency with a declarative DAG model and sandboxing. For QoS-aware scheduling, Sequoia \cite{tariq2020sequoia} offers a plug-and-play framework for multiple QoS policies, while Astrea \cite{jarachanthan2022astrea} models function orchestration as a DAG optimization problem considering cost and QoS. Resource-efficient approaches like Fifer \cite{gunasekaran2020fifer} and NEPTUNE+ \cite{baresi2023dependency} use dependency-aware modeling to reduce resource and energy use without extra SLO violations. For GPU workloads under SLOs, Protean \cite{bhasi2024towards} introduces GPU-aware scheduling and batching. Hybrid schemes address SLA violations under bursty workloads \cite{chahal2020sla}.

\section{Conclusion}

We present FuxiElastic, an adaptive resource scheduling system for elastic production serverless platforms that jointly optimizes quota allocation, resource elasticity, and SLA guarantees in multi-tenant environments.
FuxiElastic enables efficient and fair quota allocation and provides adaptive quota recommendation and elastic upper bounds, while achieving on-demand cluster elasticity via a adaptive scaling mechanism with image-based fast provisioning.
It further defines quota satisfaction based SLAs, supports safe resource overselling, and provides proactive cluster- and task-level resource compensation under failures.
Experiments on our production-scale clusters show that FuxiElastic significantly improves resource utilization, reduces platform and user costs, achieves rapid elastic responsiveness, and enhances service reliability.

\bibliographystyle{plain}
\bibliography{sample-base}

\end{document}